\documentclass[runningheads]{llncs}

\usepackage[T1]{fontenc}
\usepackage{graphicx}
\usepackage{booktabs}
\usepackage{amsmath,amssymb}
\usepackage{algorithm}
\usepackage{algpseudocode}
\usepackage{longtable}
\usepackage{array}
\usepackage{adjustbox}
\usepackage{tabularx}
\usepackage{multirow}
\usepackage{makecell}
\usepackage{url}
\usepackage{microtype}
\usepackage{enumitem}
\usepackage{placeins}
\usepackage{rotating}
\usepackage{float}
\usepackage{pdflscape}
\usepackage{geometry}
\usepackage[misc]{ifsym}

\makeatletter
\AtBeginDocument{%
  \setlength{\oddsidemargin}{\dimexpr(\paperwidth-\textwidth)/2-1in\relax}%
  \setlength{\evensidemargin}{\oddsidemargin}%
}
\makeatother

\graphicspath{{figures/}}
\newcolumntype{L}[1]{>{\raggedright\arraybackslash}p{#1}}
\newcolumntype{C}[1]{>{\centering\arraybackslash}p{#1}}
\newcolumntype{Y}{>{\centering\arraybackslash}X}
\newcolumntype{Z}{>{\raggedright\arraybackslash}X}

\title{Autism-Oriented Emotion Coaching via Drift-Aware User-Conditional Conformal Risk Control}
\titlerunning{Autism-Oriented Online Conformal Risk Control}

\author{
Rakib Hossain\inst{1} \and
Mahmood Menon Khan\inst{2} \and
Karishma Sethi\inst{3} \and
Mahbubul Islam\inst{4} \and
Lisan Al Amin\inst{1} \and
Thanh Thi Nguyen\inst{5}
}

\authorrunning{R. Hossain et al.}

\institute{
Cognitive Links LLC, USA
\and
Washington University of Science and Technology, Springfield, VA, USA
\and
Health Resources and Services Administration, Department of Health and Human Services, USA
\and
United International University, Dhaka, Bangladesh
\and
University of the Sunshine Coast, Queensland, Australia\\
\email{tnguyen5@usc.edu.au}
}

\begin{document}
\raggedbottom
\maketitle

\begin{abstract}
Autism-oriented emotion coaching motivates uncertainty-aware decisions because expression style, sensing conditions, and interaction context can change during use. This paper presents Online DUO-CRC, a drift-aware user-conditional method built on conformal risk-control calibration for multimodal emotion coaching. The method combines frozen audio-visual encoders, an asymmetric set loss, shrinkage between global and onboarding-based user thresholds, and rolling label-dependent online recalibration. Experiments on CREMA-D and RAVDESS use actor identity as a reproducible user proxy and evaluate clean, mild-drift, and severe-drift probability streams. Under severe drift, Online DUO-CRC reduces empirical set risk relative to deterministic Top-1 prediction by 61.6\% on CREMA-D and 56.4\% on RAVDESS while avoiding the broad sets produced by highly conservative baselines. These results demonstrate an empirical risk--set-size trade-off under the tested protocol; they do not establish clinical validity for autistic users or a distribution-free user-level guarantee for the shrinkage and online adaptations.
\end{abstract}

\section{Introduction}
AI-supported tools for neurodevelopmental conditions are increasingly considered for home routines, therapy support, education, and social communication assistance \cite{perry2024ai,iannone2023breaking}. Autism-oriented emotion technologies are especially sensitive because affective feedback can influence how a user interprets social situations, regulates behavior, or responds to caregivers. Recent work warns that emotion-recognition technologies can pose heightened risks for autistic people when they ignore context, individual variability, and downstream consequences \cite{katirai2025autism}. A systematic review of sensing technologies for emotion recognition in autism also reports that many systems remain evaluated under limited conditions, despite the fact that real use involves person-specific expression patterns and changing environments \cite{banos2024sensing}.

Multimodal emotion recognition has progressed from unimodal facial or speech classifiers toward audio-visual and cross-modal architectures that combine complementary affective cues \cite{ramaswamy2024multimodal}. For autism-oriented emotion coaching, however, improved average recognition is not enough. A model that is accurate on average may still be unsafe for a user whose expressions, camera angle, speech style, lighting, or acoustic environment differs from the calibration data. The goal should therefore shift from mean performance alone to reliable behavior for each user over time. This motivates prediction sets, abstention, and risk-aware decision rules that can express uncertainty in a way that supports caregiver oversight.

Conformal risk control provides a principled framework for converting black-box scores into risk-controlled set-valued decisions under user-defined losses \cite{angelopoulos2024crc}. Standard global calibration, however, does not account for user-specific uncertainty. Our prior RC-MEC system combined self-supervised audio-visual encoders with conformal decision layers \cite{hossain2025rcmec}. Here, we extend this framework with user-conditional threshold shrinkage, onboarding, and online adaptation. Because these additional operations are not assumed to automatically inherit the finite-sample guarantee of the underlying calibration rule, we evaluate their user-level risk empirically under actor-disjoint streams.

This work advances personalized multimodal emotion coaching through the following contributions:
\begin{itemize}
    \item A user-conditional risk formulation for autism-oriented emotion coaching, moving beyond average classification accuracy toward personalized risk assessment.

    \item DUO-CRC, a shrinkage-based calibration rule that balances global reliability with limited user-specific onboarding evidence.

    \item An online extension with rolling-buffer recalibration and entropy-based conservatism for drift-aware user adaptation without backbone retraining.

    \item A reproducible actor-as-user evaluation protocol on CREMA-D and RAVDESS, with worst-user risk, CVaR20-user risk, coverage, set size, and drift metrics.

    \item An empirical risk--set-size analysis showing lower observed risk than Top-1 and static CRC variants while avoiding the large sets of highly conservative baselines.
\end{itemize}

\section{Related Work}
This section positions the work across autism-oriented affective support, multimodal emotion recognition, and conformal uncertainty quantification.

\subsection{Autism-Oriented Affective Support}
AI and assistive technologies for autism care are promising but still early in their real-world validation~\cite{iannone2023breaking}. Reviews emphasize personalization, accessibility, caregiver involvement, privacy, and careful assessment of sustained use \cite{perry2024ai}. Emotion recognition creates an additional challenge because autistic users may express or interpret emotions differently from neurotypical populations, and models trained on typical datasets may fail silently when applied to autistic users \cite{banos2024sensing}. Recent analyses of emotion-recognition technology in autism-sensitive environments therefore emphasize context, consent, uncertainty, and avoidance of overconfident judgments \cite{katirai2025autism}. Our work does not claim clinical validation on autistic users. It provides a reproducible computational protocol for personalized risk control that can later be validated in clinical or educational studies.

\subsection{Multimodal Emotion Recognition}
Deep multimodal emotion recognition integrates speech, facial expression, video, text, and physiological signals to capture complementary affective information \cite{ramaswamy2024multimodal,lian2023survey,wu2025comprehensive}; facial-expression benchmarks such as FER-2013 have also shaped representation-learning evaluation~\cite{goodfellow2015challenges}, while related audio work explores compact spectral representations for classification~\cite{amin2026quantum}. Recent transformer and cross-modal fusion systems improve representation learning but often optimize aggregate recognition metrics \cite{khan2025memocmt}. Such metrics are valuable, yet assistive coaching also requires uncertainty-aware decisions. In this study, frozen speech and visual encoders provide the representations, while the main contribution is user-conditional calibration. The central question is whether personalized online calibration reduces observed user-level risk under drift.

\subsection{Conformal and Online Risk Control}
Conformal risk control generalizes split conformal prediction by controlling an expected monotone loss rather than only coverage \cite{angelopoulos2024crc}. This is well matched to assistive emotion coaching because some errors are more harmful than others. Online conformal prediction studies address nonstationary streams through adaptive updates and online optimization \cite{gibbs2024online,bhatnagar2023improved,areces2025online,angelopoulos2024decaying}. Privacy-aware conformal approaches are also emerging for sensitive settings \cite{penso2025privacy}. The present work focuses on user-conditional calibration under an author-specified asymmetric loss. Rather than estimating one global threshold, we combine global, user-specific, and online evidence.

\section{Methodology}
\label{sec:methodology}

\begin{figure}[!tbp]
\centering
\includegraphics[width=\linewidth]{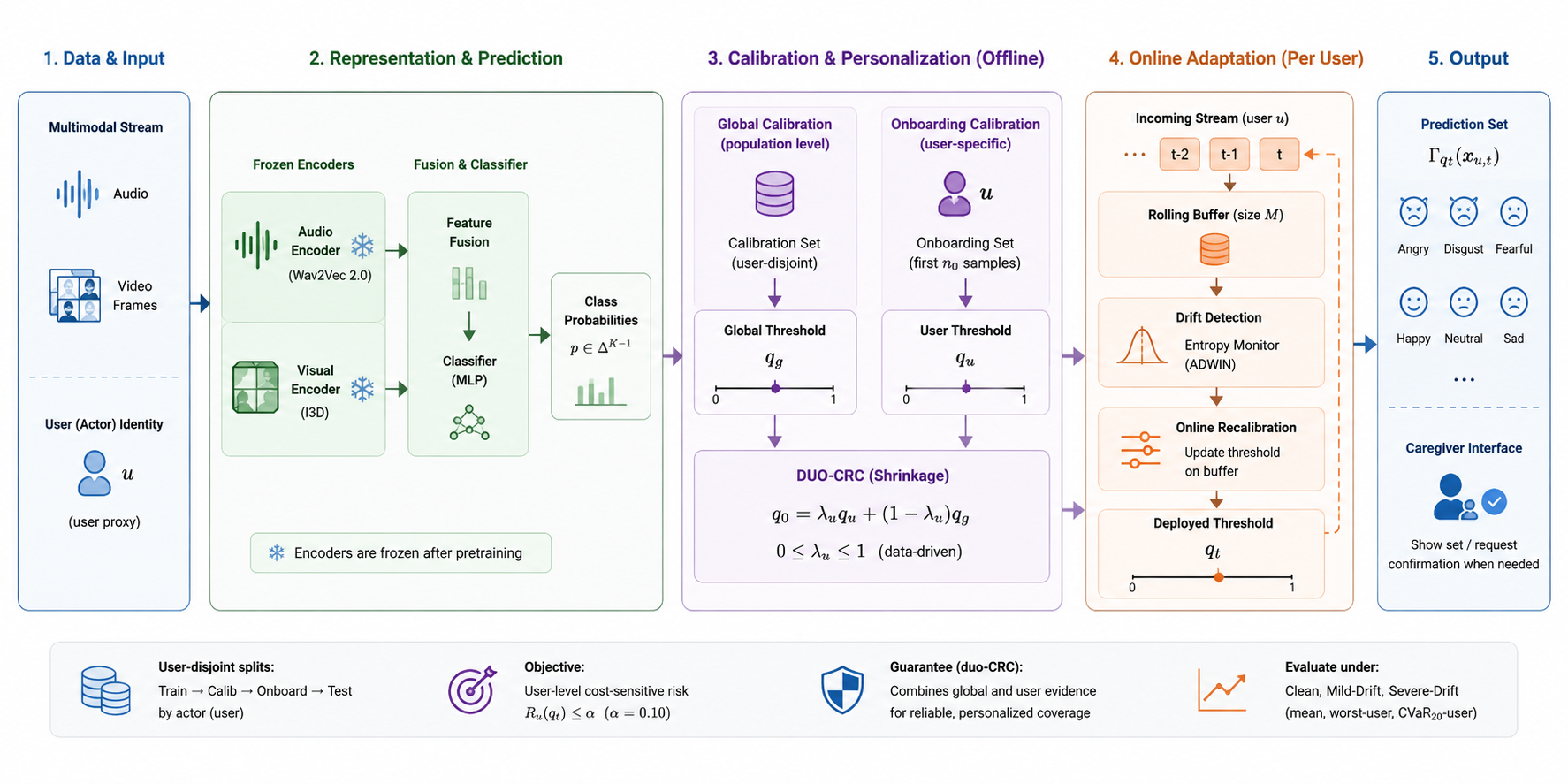}
\caption{Overview of the Online DUO-CRC framework for drift-aware user-conditional multimodal emotion coaching.}
\label{fig:framework}
\end{figure}

This section defines the user-conditional risk-control problem, describes the dataset protocol, and presents the proposed drift-aware online recalibration method. The experimental design separates representation extraction, classifier fitting, calibration, onboarding, and online evaluation so that each reported result can be traced to a reproducible stage of the pipeline. Fig.~\ref{fig:framework} summarizes the overall workflow, from multimodal input processing to global and user-specific calibration, online drift-aware threshold adaptation, and risk-controlled prediction-set output.

\subsection{Problem Formulation}
\label{subsec:problem_formulation}

Let $x_{u,t}$ denote an audio-visual input from user $u$ at stream position $t$. The predictive model produces a probability vector
\begin{equation}
    p_{u,t}=f_{\theta}(x_{u,t})\in\Delta^{K-1},
\end{equation}
where $K=6$ for the shared emotion labels, i.e., angry, disgust, fearful, happy, neutral, and sad. The corresponding label is $y_{u,t}\in\{1,\ldots,K\}$. Rather than always issuing a single emotion label, the system outputs a prediction set
\begin{equation}
    \Gamma_q(x_{u,t})=\{k:1-p_{u,t,k}\le q\},
\end{equation}
where $q\in[0,1]$ is a conformal threshold. A singleton set can be interpreted as a confident coaching label. A larger set indicates uncertainty and can be shown as plausible alternatives or used to request caregiver confirmation.

We define risk using an author-specified asymmetric cost matrix $C\in\mathbb{R}_{+}^{K\times K}$, where $C_{\hat{y},y}$ is the cost assigned to predicting $\hat{y}$ when the true label is $y$. The matrix encodes the modeling assumption that some emotion confusions should incur greater loss than others; it was not elicited from caregivers, clinicians, or autistic users. For a prediction set $S$, the normalized set loss is
\begin{equation}
    \ell(S,y)=
    \begin{cases}
        0, & y\in S,\\
        \min_{k\in S} C_{k,y}/C_{\max}, & y\notin S,
    \end{cases}
\end{equation}
where $C_{\max}=\max_{i,j}C_{i,j}$. We use the following user-level risk target as an evaluation objective:
\begin{equation}
    R_u(q)=\mathbb{E}\left[\ell(\Gamma_q(X_u),Y_u)\mid U=u\right]\le\alpha .
    \label{eq:ruq}
\end{equation}
We set $\alpha=0.10$ as a reference target and report observed mean, worst-user, and CVaR20-user risk; Eq.~\eqref{eq:ruq} is an evaluation objective rather than a claimed distribution-free guarantee for DUO-CRC.

\subsection{Datasets and Evaluation Scope}
\label{subsec:datasets_scope}

The main experiments use synchronized audio-visual data. CREMA-D provides 7,442 clips from 91 actors \cite{kaggle_cremad2026}. RAVDESS has 24 professional actors \cite{kaggle_ravdess2026}; our common-6 manifest contains 2,112 modality-file pairings representing 1,056 underlying speech performances because video modalities 01 and 02 are each paired with the corresponding modality-03 audio. Actor identity is the user proxy for user-disjoint training, calibration, onboarding, and stream evaluation; this is not clinical validation on autistic users.

Table~\ref{tab:datasets} summarizes the dataset protocol.

\begin{table}[!htbp]
\centering
\caption{Dataset roles and user-disjoint split protocols for the main audio-visual experiments.}
\label{tab:datasets}
\scriptsize
\renewcommand{\arraystretch}{0.86}
\setlength{\tabcolsep}{3pt}
\begin{adjustbox}{max width=\textwidth}
\begin{tabular}{@{} l l r r r l l @{}}
\toprule
\textbf{Dataset} & \textbf{Modality} & \textbf{Paired rows} & \textbf{Users} & \textbf{Labels} & \textbf{Split protocol} & \textbf{Experimental role} \\
\midrule
CREMA-D   & audio+video & 7\,442 & 91 & 6 & 55/18/18 users     & main multimodal track \\
RAVDESS   & audio+video & 2\,112 & 24 & 6 & 14/5/5 users       & secondary multimodal track \\
\bottomrule
\end{tabular}
\end{adjustbox}
\vspace{0.5em}
\par\footnotesize
\noindent\textit{Note:} RAVDESS paired rows correspond to 1,056 underlying common-6 speech performances.
\end{table}

\subsection{Representation Extraction and Predictive Model}
\label{subsec:representation_model}

Let $a_i$ denote an audio segment and let $v_i=(r_{i,1},\ldots,r_{i,m})$ denote $m$ sampled RGB frames from the corresponding video. We use frozen encoders so that the experiment remains feasible and reproducible on limited GPU resources. For audio, final hidden states $h_{1:T}^{a}$ are pooled as
\begin{equation}
    z_i^{a}=
    \left[
    \mathrm{mean}(h_{1:T}^{a});
    \mathrm{std}(h_{1:T}^{a})
    \right]\in\mathbb{R}^{1536}.
\end{equation}
For video, each sampled frame is embedded by a frozen visual encoder $g(\cdot)$ and pooled as
\begin{equation}
    z_i^{v}=
    \left[
    \mathrm{mean}(g(r_{i,1}),\ldots,g(r_{i,m}));
    \mathrm{std}(g(r_{i,1}),\ldots,g(r_{i,m}))
    \right]\in\mathbb{R}^{1024}.
\end{equation}
The fused representation is the normalized concatenation
\begin{equation}
    z_i=\frac{[z_i^{a};z_i^{v}]}{\|[z_i^{a};z_i^{v}]\|_2}\in\mathbb{R}^{2560}.
\end{equation}
A lightweight multilayer perceptron maps $z_i$ to class probabilities $p_i=f_\theta(z_i)$. The classifier is intentionally modest, consistent with work on compact models under resource constraints~\cite{al2025uncovering}, because the contribution is user-conditional calibration rather than a new backbone. Table~\ref{tab:implementation_details} lists the implementation details.

\begin{table}[htbp]
\centering
\caption{Implementation details for feature extraction and classifier training.}
\label{tab:implementation_details}
\scriptsize
\renewcommand{\arraystretch}{0.90}
\begin{adjustbox}{max width=\textwidth}
\begin{tabular}{p{0.24\textwidth}p{0.84\textwidth}}
\toprule
\textbf{Component} & \textbf{Configuration} \\
\midrule
Audio representation & Frozen \texttt{facebook/wav2vec2-base-960h}; mono audio resampled to 16 kHz and truncated or zero-padded to 4.0 s; mean and standard-deviation pooling over final hidden states, giving a 1,536-dimensional vector. \\
Visual representation & Frozen \texttt{openai/clip-vit-base-patch32}; six uniformly sampled RGB frames per video resized to $224\times224$; mean and standard-deviation pooling over frame features, giving a 1,024-dimensional vector. \\
Multimodal fusion & Audio and video vectors are concatenated and $\ell_2$ normalized, giving a 2,560-dimensional fused vector. \\
Classifier & Two-hidden-layer MLP with hidden dimensions 512 and 256, LayerNorm, GELU activation, dropout 0.25, and weighted cross-entropy. \\
Training protocol & StandardScaler is fitted only on model-training users. Models are trained with AdamW, learning rate $10^{-3}$, weight decay $10^{-4}$, ReduceLROnPlateau scheduling, gradient clipping at norm 5.0, and weighted sampling. \\
Epochs and batch size & CREMA-D uses batch size 128, maximum 80 epochs, and early-stopping patience 12. RAVDESS uses batch size 64, maximum 120 epochs, and early-stopping patience 18. \\
Reproducibility & Random seed 42; experiments run in a Kaggle notebook with NVIDIA Tesla T4 GPUs. \\
\bottomrule
\end{tabular}
\end{adjustbox}
\end{table}

\subsection{User-Disjoint Calibration Protocol}
\label{subsec:user_disjoint_protocol}

The split protocol prevents user leakage between model fitting, calibration, and evaluation. Training users are used only to train the predictive classifier, and a validation subset from those users is used for early stopping. Global calibration users are used only to estimate pooled conformal and CRC thresholds. Held-out test users are used only for onboarding and online-stream evaluation. Each held-out user receives 12 onboarding examples, with two samples per label when available. The remaining samples form that user's online stream. Table~\ref{tab:split_details} reports the final split statistics.

\begin{table}[htbp]
\centering
\caption{User-disjoint split sizes and other statistics for the main multimodal experiments.}
\label{tab:split_details}
\scriptsize
\renewcommand{\arraystretch}{1.2}
\begin{tabular}{lcc}
\toprule
\textbf{Statistic} & \textbf{CREMA-D} & \textbf{RAVDESS} \\
\midrule
Users               & 91   & 24   \\
Train users         & 55   & 14   \\
Global-calibration users   & 18   & 5    \\
Test users          & 18   & 5    \\
Model train samples & 3783 & 1036 \\
Model validation samples  & 713  & 196  \\
Global calibration samples & 1476 & 440  \\
Onboard samples     & 216  & 60   \\
Online stream samples & 1254 & 380  \\
Onboard per user    & 12   & 12   \\
Online per user     & 64--70 & 76   \\
Number of labels    & 6    & 6    \\
Audio paths         & 7442 & 2112 \\
Video paths         & 7442 & 2112 \\
\bottomrule
\end{tabular}
\end{table}

\subsection{Global, User, and Shrinkage Thresholds}
\label{subsec:threshold_construction}

For any calibration set $\mathcal{D}$, the empirical set risk at threshold $q$ is
\begin{equation}
    \widehat{R}_{\mathcal{D}}(q)=
    \frac{1}{|\mathcal{D}|}
    \sum_{(x_i,y_i)\in\mathcal{D}}
    \ell(\Gamma_q(x_i),y_i).
\end{equation}
We use the empirical risk threshold
\begin{equation}
    Q(\mathcal{D},\alpha)=
    \inf\{q\in[0,1]:\widehat{R}_{\mathcal{D}}(q)\le\alpha\}.
\end{equation}
Global CRC uses $q_g=Q(\mathcal{D}_g,\alpha)$. Here $Q$ is an empirical CRC-style calibration rule; no finite-sample guarantee is claimed after DUO shrinkage or online adaptation. Global CP uses $s(x,y)=1-p_y(x)$ and the split-conformal quantile
\begin{equation}
    q_{\mathrm{CP}}=
    \mathrm{Quantile}_{\lceil(n+1)(1-\alpha)\rceil/n}
    \{1-p_{i,y_i}:(x_i,y_i)\in\mathcal{D}_g\}.
\end{equation}

For a held-out user $u$, direct estimation from the onboarding set $\mathcal{D}_u^0$ can be unstable because only a few labeled samples are available. DUO-CRC therefore interpolates between the global threshold and the user threshold:
\begin{equation}
    q_{u}^{\mathrm{DUO}}=(1-w_u)q_g+w_uq_u,
    \qquad
    w_u=\frac{n_u}{n_u+\lambda},
\end{equation}
where $q_u=Q(\mathcal{D}_u^0,\alpha)$, $n_u=|\mathcal{D}_u^0|$, and $\lambda=24$. With 12 onboarding samples, the user-specific threshold receives one third of the weight. Algorithm~\ref{alg:thresholds} summarizes the static threshold construction.

\begin{algorithm}[htbp]
\caption{Static global, user, and shrinkage thresholds}
\label{alg:thresholds}
\small
\begin{algorithmic}[1]
\Require Global calibration set $\mathcal{D}_g$, onboarding set $\mathcal{D}_u^0$, target risk $\alpha$, shrinkage constant $\lambda$
\State $q_g\leftarrow Q(\mathcal{D}_g,\alpha)$
\State $q_u\leftarrow Q(\mathcal{D}_u^0,\alpha)$
\State $w_u\leftarrow |\mathcal{D}_u^0|/(|\mathcal{D}_u^0|+\lambda)$
\State $q_u^{\mathrm{DUO}}\leftarrow (1-w_u)q_g+w_uq_u$
\State \Return $q_g$, $q_u$, and $q_u^{\mathrm{DUO}}$
\end{algorithmic}
\end{algorithm}

\subsection{Online Drift-Aware Recalibration}
\label{subsec:online_recalibration}

After onboarding, samples arrive sequentially and evaluation assumes the true label becomes available after each prediction. The rolling buffer $\mathcal{B}_{u,t}$ therefore contains recent labeled examples; without timely label feedback, this update is unavailable:
\begin{equation}
    q_{u,t}^{\mathrm{online}}=
    (1-w_{u,t})q_g+w_{u,t}q_{u,t}^{\mathrm{buffer}},
    \qquad
    w_{u,t}=
    \frac{|\mathcal{B}_{u,t}|}{|\mathcal{B}_{u,t}|+\lambda}.
\end{equation}
The drift signal combines predictive entropy and recent nonconformity. Normalized entropy is
\begin{equation}
    H(p)=-\frac{1}{\log K}\sum_{k=1}^{K}p_k\log p_k .
\end{equation}
Let $\tau_H$ be the larger of the global-calibration 90th percentile of entropy and the onboarding 90th percentile for user $u$. Let $\bar{s}_{u,t}$ denote the recent average true-label nonconformity score in the rolling buffer. The drift indicator is
\begin{equation}
    d_{u,t}=
    \mathbb{I}\left[
    H(p_{u,t})>\tau_H
    \;\lor\;
    \bar{s}_{u,t}>q_g
    \right].
\end{equation}
The deployed threshold is
\begin{equation}
    \tilde{q}_{u,t}=
    \min(1,q_{u,t}^{\mathrm{online}}+\delta d_{u,t}).
\end{equation}
We use a 48-sample buffer and $\delta=0.08$. The increment applies only to the current recomputed threshold and is not accumulated across alarms. Algorithm~\ref{alg:duocrc} summarizes the procedure.

\begin{algorithm}[htbp]
\caption{Online DUO-CRC for user-conditional risk control}
\label{alg:duocrc}
\small
\begin{algorithmic}[1]
\Require $q_g$, onboarding sets $\mathcal{D}_u^0$, target risk $\alpha$, shrinkage constant $\lambda$, drift increment $\delta$
\For{each held-out user $u$}
    \State Initialize $\mathcal{B}_{u,0}\leftarrow\mathcal{D}_u^0$
    \For{each stream example $x_{u,t}$}
        \State Compute probabilities $p_{u,t}=f_\theta(x_{u,t})$
        \State Estimate $q_{u,t}^{\mathrm{buffer}}\leftarrow Q(\mathcal{B}_{u,t-1},\alpha)$
        \State Compute $w_{u,t}=|\mathcal{B}_{u,t-1}|/(|\mathcal{B}_{u,t-1}|+\lambda)$
        \State Set $q_{u,t}^{\mathrm{online}}=(1-w_{u,t})q_g+w_{u,t}q_{u,t}^{\mathrm{buffer}}$
        \State Compute drift indicator $d_{u,t}$ using entropy and recent nonconformity
        \State Set $\tilde{q}_{u,t}=\min(1,q_{u,t}^{\mathrm{online}}+\delta d_{u,t})$
        \State Return $\Gamma_{\tilde{q}_{u,t}}(x_{u,t})=\{k:1-p_{u,t,k}\le\tilde{q}_{u,t}\}$
        \State After feedback, update rolling buffer $\mathcal{B}_{u,t}$
    \EndFor
\EndFor
\end{algorithmic}
\end{algorithm}

\begin{table}[!tbp]
\centering
\caption{Risk-control and drift-evaluation settings.}
\label{tab:drift_details}
\scriptsize
\renewcommand{\arraystretch}{0.90}
\begin{adjustbox}{max width=\textwidth}
\begin{tabular}{p{0.28\textwidth}p{0.66\textwidth}}
\toprule
\textbf{Component} & \textbf{Configuration} \\
\midrule
Risk target & $\alpha=0.10$ is used as the reference empirical risk target. \\
Prediction sets & Sets are formed using $s(x,k)=1-p_k(x)$ and $\Gamma_q(x)=\{k:1-p_k(x)\le q\}$. Empty sets are replaced by the top-1 class. \\
Loss function & Author-specified asymmetric set loss assigning different costs to emotion confusions. \\
Compared methods & Top-1, Global CP, Global CRC, User CRC, static DUO-CRC, and Online DUO-CRC. \\
Shrinkage & DUO-CRC uses $w_u=n_u/(n_u+\lambda)$ with $\lambda=24$ to combine global and user-specific calibration evidence. \\
Online update & A 48-sample labeled buffer recomputes the user threshold; post-prediction label feedback is required. \\
Drift signal & High entropy or recent true-label nonconformity triggers a current-step increment $\delta=0.08$, capped at 1.0. \\
Drift scenarios & Clean uses original probabilities; mild/severe settings apply label-dependent probability perturbations to the second half of each user stream. \\
Primary metrics & Asymmetric set risk, worst-user risk, CVaR20-user risk, coverage, miscoverage, set size, singleton rate, and trajectory risk. \\
\bottomrule
\end{tabular}
\end{adjustbox}
\end{table}

\subsection{Baselines and Metrics}
\label{subsec:baselines_metrics}

We compare Top-1, Global CP, Global CRC, User CRC, static DUO-CRC, and Online DUO-CRC (Table~\ref{tab:drift_details}). Mild and severe drift perturb the second half of each user stream by moving probability mass away from the true label toward a predefined confusable class. Because the perturbation and one drift signal use ground truth, this is a label-dependent probability stress test rather than label-independent raw-sensor drift.

Predictive quality is reported using accuracy, macro-F1, NLL, Brier score, and ECE; calibration quality uses asymmetric set risk, coverage, set size, worst-user risk, and CVaR20-user risk. CVaR20 averages the worst 20\% of held-out users; with five RAVDESS test actors it therefore equals the single worst actor. Results use one actor split and seed 42 and are interpreted descriptively. Complete results appear in Appendix Table~\ref{tab:fullresults}.

\section{Results and Discussion}
\label{sec:results_discussion}

The results examine whether user-conditional online calibration reduces empirical risk under drift while maintaining informative prediction sets. We first report predictive quality, then analyze severe-drift risk, improvement over deterministic and static baselines, and worst-user stream behavior. We conclude by discussing the scope and limitations of the findings.

\subsection{Predictive Model Quality}
\label{subsec:predictive_quality}

We evaluate the fused audio-visual model on both datasets. Table~\ref{tab:modelperf} reports held-out test-user performance. Predictive modeling is not the primary contribution; these metrics establish the probability source used by the subsequent calibration analysis. Appendix~\ref{app:modality} compares audio-only, video-only, and fused models; fusion gives the strongest overall predictive performance on both datasets.

\begin{table}[!htbp]
\centering
\caption{Held-out test-user performance of the fused audio-visual models used for calibration.}
\label{tab:modelperf}
\scriptsize
\renewcommand{\arraystretch}{0.86}
\setlength{\tabcolsep}{3pt}
\begin{adjustbox}{max width=\textwidth}
\begin{tabular}{@{} l l c c c c c c c c c @{}}
\toprule
\textbf{Dataset} & \textbf{Modality} & \textbf{Rows} & \textbf{Dim.} & \textbf{Acc.} & \makecell{\textbf{Bal.}\\\textbf{acc.}} & \makecell{\textbf{Macro}\\\textbf{F1}} & \makecell{\textbf{Weighted}\\\textbf{F1}} & \textbf{NLL} & \textbf{Brier} & \textbf{ECE} \\
\midrule
CREMA-D & fused & 1470 & 2560 & 0.663 & 0.658 & 0.656 & 0.659 & 1.268 & 0.535 & 0.197 \\
RAVDESS & fused & 440  & 2560 & 0.650 & 0.667 & 0.630 & 0.641 & 2.029 & 0.604 & 0.257 \\
\bottomrule
\end{tabular}
\end{adjustbox}
\vspace{0.5em}
\par\footnotesize
\noindent\textit{Note:} Rows $=$ number of test samples;\quad
Dim. $=$ feature dimension;\quad
NLL $=$ negative log-likelihood;\quad
ECE $=$ expected calibration error.
\end{table}

The frozen audio-visual representation provides the probability source for the calibration layer without end-to-end encoder fine-tuning, while personalization modifies calibration state rather than model weights. Runtime and memory were not benchmarked; therefore, we make no measured deployment-efficiency claim.

\subsection{Severe-Drift Empirical Risk}
\label{subsec:severe_drift_risk}

Table~\ref{tab:severeresults} presents the severe-drift comparison, the strongest synthetic stress setting evaluated. Severe drift applies the label-dependent probability perturbation described above to the second half of each user stream; it is not intended to model a specific raw audio-visual corruption.

\begin{table}[!htbp]
\centering
\caption{Complete severe-drift risk-control comparison with all reported metrics. Lower risk, worst-user risk, CVaR20-user risk, and miscoverage are better. Smaller average set size indicates greater decision efficiency.}
\label{tab:severeresults}
\footnotesize
\renewcommand{\arraystretch}{0.9}
\setlength{\tabcolsep}{2pt}
\resizebox{\textwidth}{!}{%
\begin{tabular}{@{} l l c c c c c c c c @{}}
\toprule
\textbf{Dataset} & \textbf{Method} & \textbf{$n$} & \textbf{Risk} & \makecell{\textbf{Worst-user}\\\textbf{risk}} & \makecell{\textbf{CVaR20-user}\\\textbf{risk}} & \textbf{Miscoverage} & \textbf{Coverage} & \makecell{\textbf{Avg. set}\\\textbf{size}} & \makecell{\textbf{Singleton}\\\textbf{rate}} \\
\midrule
\multirow{6}{*}{CREMA-D} & Top-1 & \multirow{6}{*}{1254} & 0.209 & 0.344 & 0.306 & 0.365 & 0.635 & 1.000 & 1.000 \\
                         & Global CP &                & 0.023 & 0.071 & 0.060 & 0.044 & 0.956 & 4.168 & 0.160 \\
                         & Global CRC &               & 0.085 & 0.193 & 0.170 & 0.162 & 0.838 & 2.900 & 0.262 \\
                         & User CRC   &               & 0.093 & 0.189 & 0.162 & 0.163 & 0.837 & 2.653 & 0.436 \\
                         & DUO-CRC    &               & 0.100 & 0.181 & 0.159 & 0.181 & 0.819 & 2.523 & 0.374 \\
                         & Online DUO-CRC &          & 0.080 & 0.123 & 0.107 & 0.146 & 0.854 & 3.215 & 0.346 \\
\midrule  
\multirow{6}{*}{RAVDESS} & Top-1 & \multirow{6}{*}{380} & 0.230 & 0.421 & 0.421 & 0.379 & 0.621 & 1.000 & 1.000 \\
                         & Global CP &                & 0.162 & 0.346 & 0.346 & 0.276 & 0.724 & 1.705 & 0.439 \\
                         & Global CRC &               & 0.200 & 0.383 & 0.383 & 0.332 & 0.668 & 1.429 & 0.579 \\
                         & User CRC   &               & 0.024 & 0.093 & 0.093 & 0.045 & 0.955 & 4.613 & 0.182 \\
                         & DUO-CRC    &               & 0.191 & 0.371 & 0.371 & 0.321 & 0.679 & 1.508 & 0.532 \\
                         & Online DUO-CRC &          & 0.100 & 0.170 & 0.170 & 0.168 & 0.832 & 2.766 & 0.479 \\
\bottomrule
\end{tabular}%
}
\vspace{0.5em}
\par\footnotesize
\noindent\textit{Note:} $n$ $=$ number of test samples; \quad
CVaR20-user risk $=$ mean risk over the worst 20\% of held-out users.
\end{table}

The most conservative methods, particularly Global CP on CREMA-D and User CRC on RAVDESS, obtain low risk by returning large prediction sets. Online DUO-CRC is therefore not claimed to minimize risk alone; instead, it provides an empirical risk--set-size trade-off, reducing risk relative to Top-1 and static CRC variants while avoiding the broadest sets. Complete results are provided in Appendix Table~\ref{tab:fullresults}.

Fig.~\ref{fig:frontier} illustrates this trade-off. Top-1 occupies the high-risk, smallest-set region, while conservative set predictors reduce risk using larger outputs. Online DUO-CRC lies between these extremes, with lower observed risk than Top-1 and static DUO-CRC without the largest prediction sets. In Figs.~\ref{fig:frontier}, \ref{fig:worstuser}, and \ref{fig:trajectory}, ``caregiver-aligned risk'' denotes the application-motivated, author-specified asymmetric set-risk metric used throughout the experiments.

\begin{figure}[!htbp]
\centering
\begin{minipage}{0.48\linewidth}
\centering
\includegraphics[width=\linewidth]{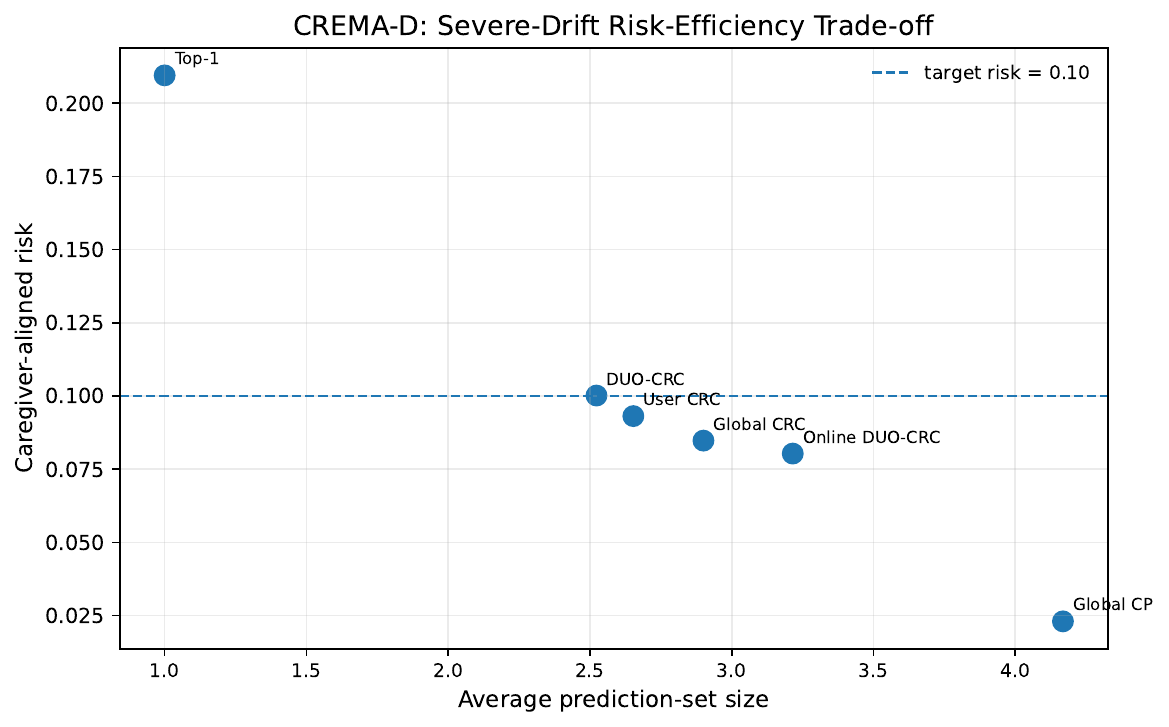}
\end{minipage}\hfill
\begin{minipage}{0.48\linewidth}
\centering
\includegraphics[width=\linewidth]{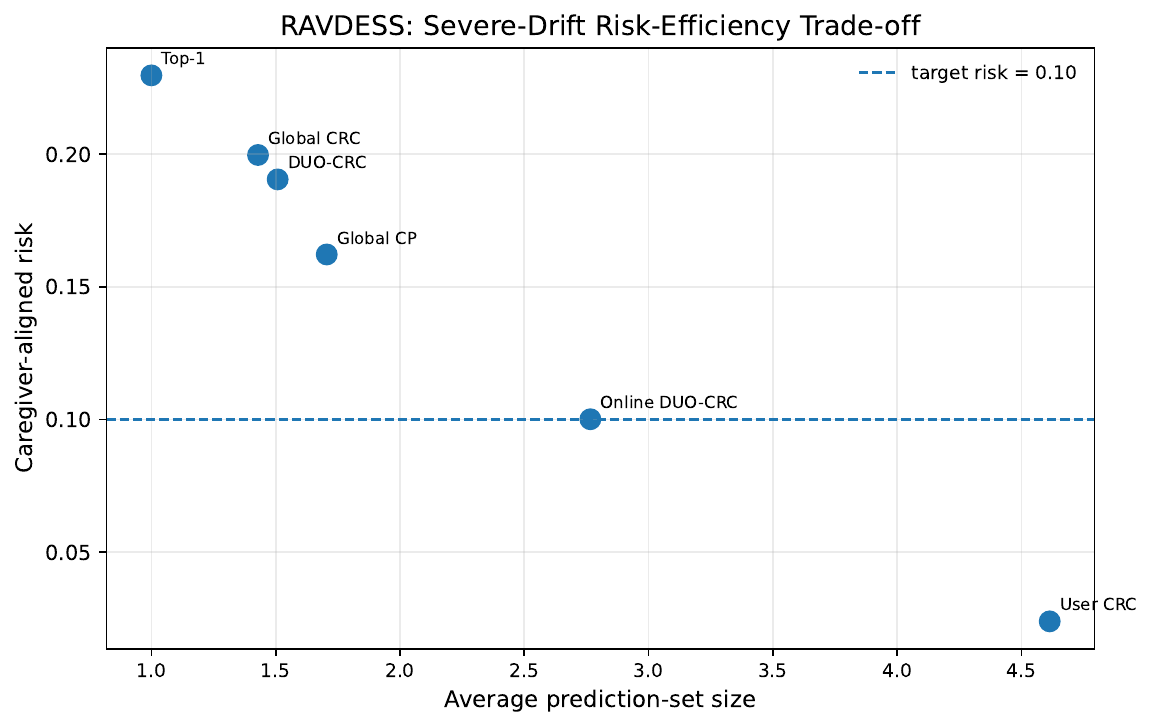}
\end{minipage}
\caption{Severe-drift risk-efficiency frontier for the two main multimodal datasets. Online DUO-CRC moves substantially below Top-1 and static DUO-CRC while avoiding the largest set sizes used by the most conservative methods.}
\label{fig:frontier}
\end{figure}

\subsection{Improvement Over Deterministic and Static Baselines}
\label{subsec:improvement}

Table~\ref{tab:improvement} reports the full improvement calculation across clean, mild-drift, and severe-drift streams. This table is included to avoid selecting only the most favorable condition. It compares Online DUO-CRC with Top-1 prediction, Global CRC, and static DUO-CRC, which represent deterministic prediction, pooled risk control, and non-online personalization, respectively.

\begin{table}[!htbp]
\centering
\caption{Relative improvement of Online DUO-CRC over deterministic and static baselines across clean, mild-drift, and severe-drift streams. Positive percentages indicate reduction.}
\label{tab:improvement}
\footnotesize
\renewcommand{\arraystretch}{0.86}
\setlength{\tabcolsep}{2pt}
\resizebox{\textwidth}{!}{%
\begin{tabular}{@{} l l l r r r r r r r r @{}}
\toprule
\textbf{Dataset} & \textbf{Scenario} & \textbf{Baseline} & \makecell{\textbf{Online}\\\textbf{risk}} & \makecell{\textbf{Baseline}\\\textbf{risk}} & \makecell{\textbf{Risk}\\\textbf{reduction}} & \makecell{\textbf{Online}\\\textbf{worst-user}} & \makecell{\textbf{Baseline}\\\textbf{worst-user}} & \makecell{\textbf{Worst-user}\\\textbf{reduction}} & \makecell{\textbf{Online}\\\textbf{set size}} & \makecell{\textbf{Baseline}\\\textbf{set size}} \\
\midrule
\multirow{9}{*}[-0.3em]{CREMA-D}
& \multirow{3}{*}[-0.2em]{Clean}
& Top-1       & 0.103 & 0.194 & 46.6\%  & 0.164 & 0.344 & 52.3\% & 1.726 & 1.000 \\
& & Global CRC & 0.103 & 0.092 & -12.0\% & 0.164 & 0.206 & 20.4\% & 1.726 & 1.730 \\
& & DUO-CRC    & 0.103 & 0.105 & 1.9\%   & 0.164 & 0.191 & 14.2\% & 1.726 & 1.603 \\
\addlinespace[2pt]
& \multirow{3}{*}[-0.2em]{Mild drift}
& Top-1       & 0.096 & 0.199 & 51.8\%  & 0.136 & 0.344 & 60.6\% & 2.274 & 1.000 \\
& & Global CRC & 0.096 & 0.090 & -7.1\%  & 0.136 & 0.199 & 31.7\% & 2.274 & 2.118 \\
& & DUO-CRC    & 0.096 & 0.105 & 8.8\%   & 0.136 & 0.191 & 29.1\% & 2.274 & 1.911 \\
\addlinespace[2pt]
& \multirow{3}{*}[-0.2em]{Severe drift}
& Top-1       & 0.080 & 0.209 & 61.6\%  & 0.123 & 0.344 & 64.3\% & 3.215 & 1.000 \\
& & Global CRC & 0.080 & 0.085 & 5.2\%   & 0.123 & 0.193 & 36.3\% & 3.215 & 2.900 \\
& & DUO-CRC    & 0.080 & 0.100 & 19.8\%  & 0.123 & 0.181 & 32.3\% & 3.215 & 2.523 \\
\midrule
\multirow{9}{*}[-0.3em]{RAVDESS}
& \multirow{3}{*}[-0.2em]{Clean}
& Top-1       & 0.165 & 0.214 & 22.8\%  & 0.345 & 0.401 & 14.1\% & 1.355 & 1.000 \\
& & Global CRC & 0.165 & 0.193 & 14.3\%  & 0.345 & 0.376 & 8.4\%  & 1.355 & 1.150 \\
& & DUO-CRC    & 0.165 & 0.183 & 9.7\%   & 0.345 & 0.364 & 5.4\%  & 1.355 & 1.216 \\
\addlinespace[2pt]
& \multirow{3}{*}[-0.2em]{Mild drift}
& Top-1       & 0.149 & 0.220 & 32.2\%  & 0.314 & 0.414 & 24.1\% & 2.221 & 1.000 \\
& & Global CRC & 0.149 & 0.194 & 23.1\%  & 0.314 & 0.376 & 16.4\% & 2.221 & 1.153 \\
& & DUO-CRC    & 0.149 & 0.183 & 18.4\%  & 0.314 & 0.364 & 13.7\% & 2.221 & 1.229 \\
\addlinespace[2pt]
& \multirow{3}{*}[-0.2em]{Severe drift}
& Top-1       & 0.100 & 0.230 & 56.4\%  & 0.170 & 0.421 & 59.7\% & 2.766 & 1.000 \\
& & Global CRC & 0.100 & 0.200 & 49.9\%  & 0.170 & 0.383 & 55.7\% & 2.766 & 1.429 \\
& & DUO-CRC    & 0.100 & 0.191 & 47.4\%  & 0.170 & 0.371 & 54.3\% & 2.766 & 1.508 \\
\bottomrule
\end{tabular}%
}
\vspace{0.5em}
\par\footnotesize
\noindent\textit{Note:} Set-size columns report average prediction-set size.
\end{table}

Under severe drift, Online DUO-CRC reduces mean asymmetric set risk relative to Top-1 by 61.6\% on CREMA-D and 56.4\% on RAVDESS, and worst-user risk by 64.3\% and 59.7\%, respectively. Relative to static DUO-CRC, mean risk decreases by 19.8\% and 47.4\%. These empirical gains show the benefit of online threshold adaptation under the tested synthetic drift.

\begin{figure}[tbp]
\centering
\includegraphics[width=0.6\linewidth]{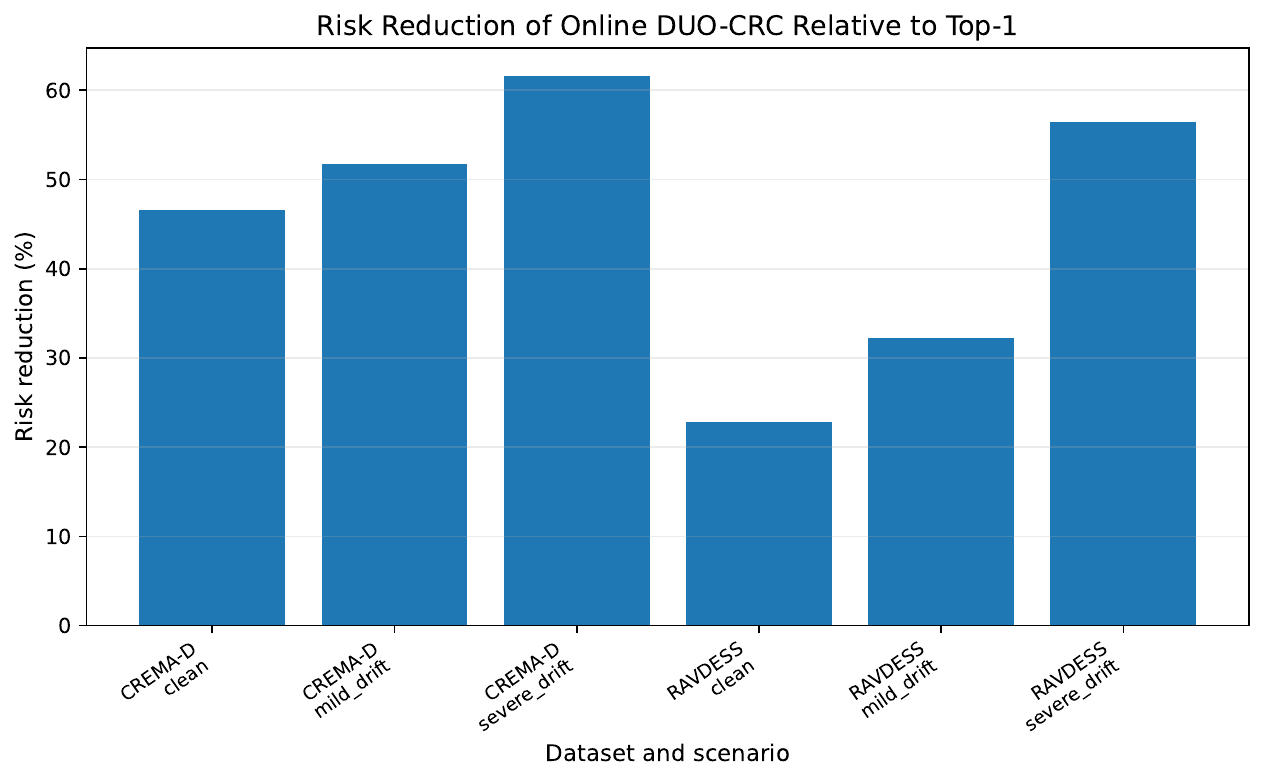}
\caption{Risk reduction of Online DUO-CRC relative to Top-1 across datasets and synthetic drift scenarios. The largest gains occur under severe drift.}
\label{fig:reduction}
\end{figure}

Fig.~\ref{fig:reduction} shows the largest reductions under severe synthetic drift. Within this protocol, the result supports combining onboarding-based personalization with rolling-buffer threshold updates rather than retaining a fixed post-onboarding threshold.

\subsection{Worst-User and Stream Behavior}
\label{subsec:worst_user_stream}

\begin{figure}[htbp]
\centering
\includegraphics[width=0.6\linewidth]{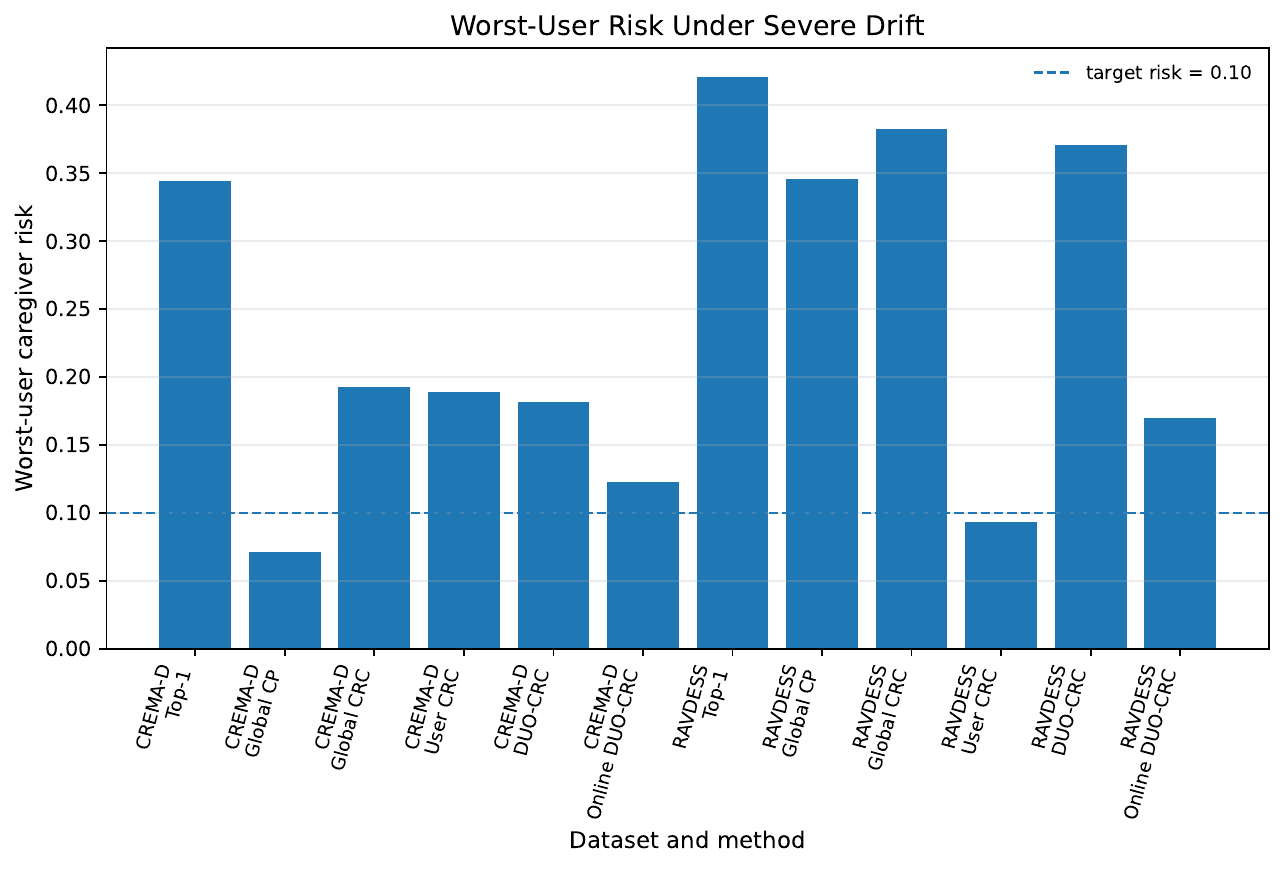}
\caption{Worst-user asymmetric set risk under severe drift. Lower values indicate lower observed risk for the worst-performing held-out user.}
\label{fig:worstuser}
\end{figure}

Average performance can hide substantial between-user variation. We therefore report worst-user and CVaR-style user risk in addition to mean risk. Fig.~\ref{fig:worstuser} summarizes severe-drift worst-user risk, where Online DUO-CRC achieves lower observed risk than Top-1, Global CRC, and static DUO-CRC on both datasets.

\begin{figure}[!htbp]
\centering
\begin{minipage}{0.48\linewidth}
\centering
\includegraphics[width=\linewidth]{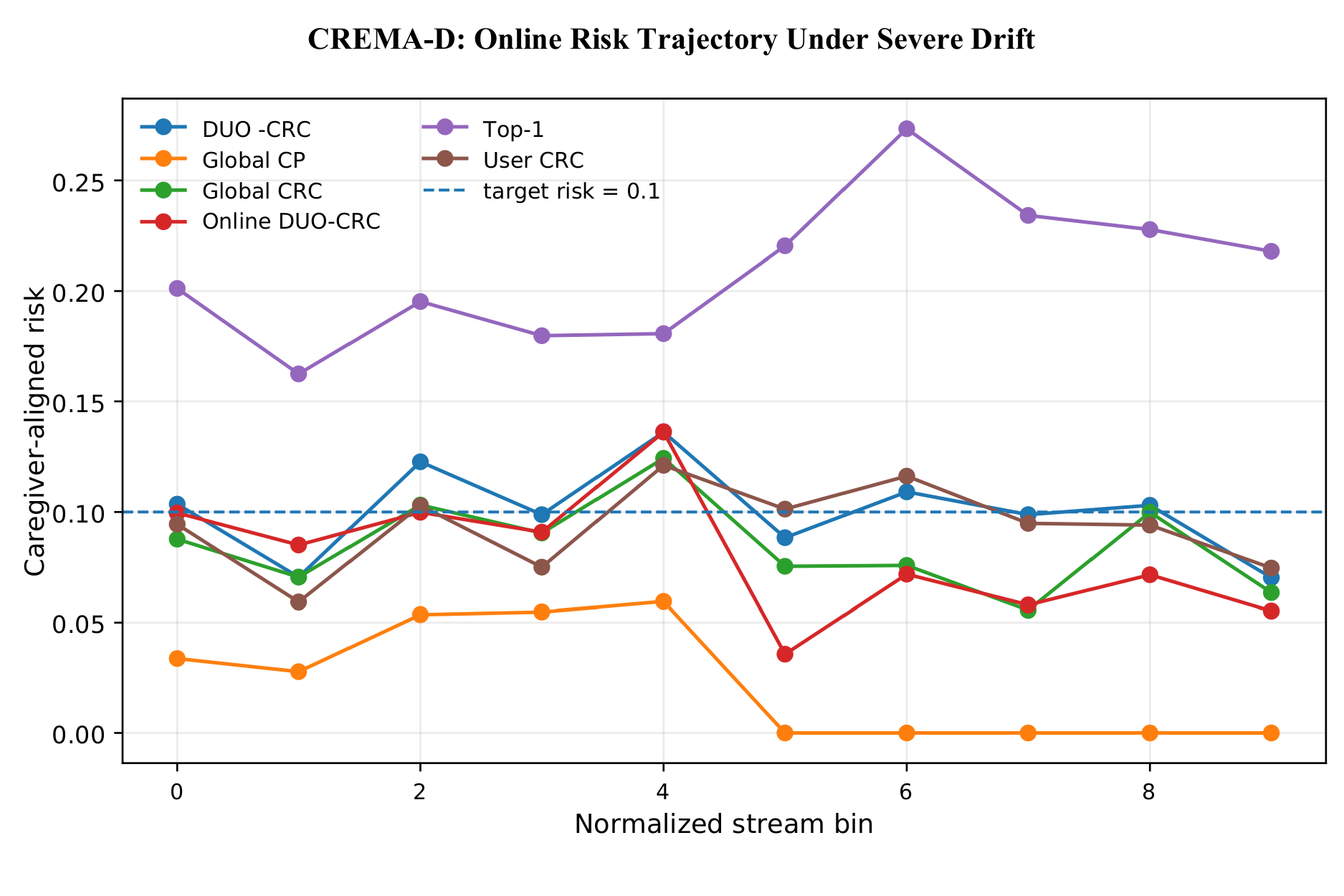}
\end{minipage}\hfill
\begin{minipage}{0.48\linewidth}
\centering
\includegraphics[width=\linewidth]{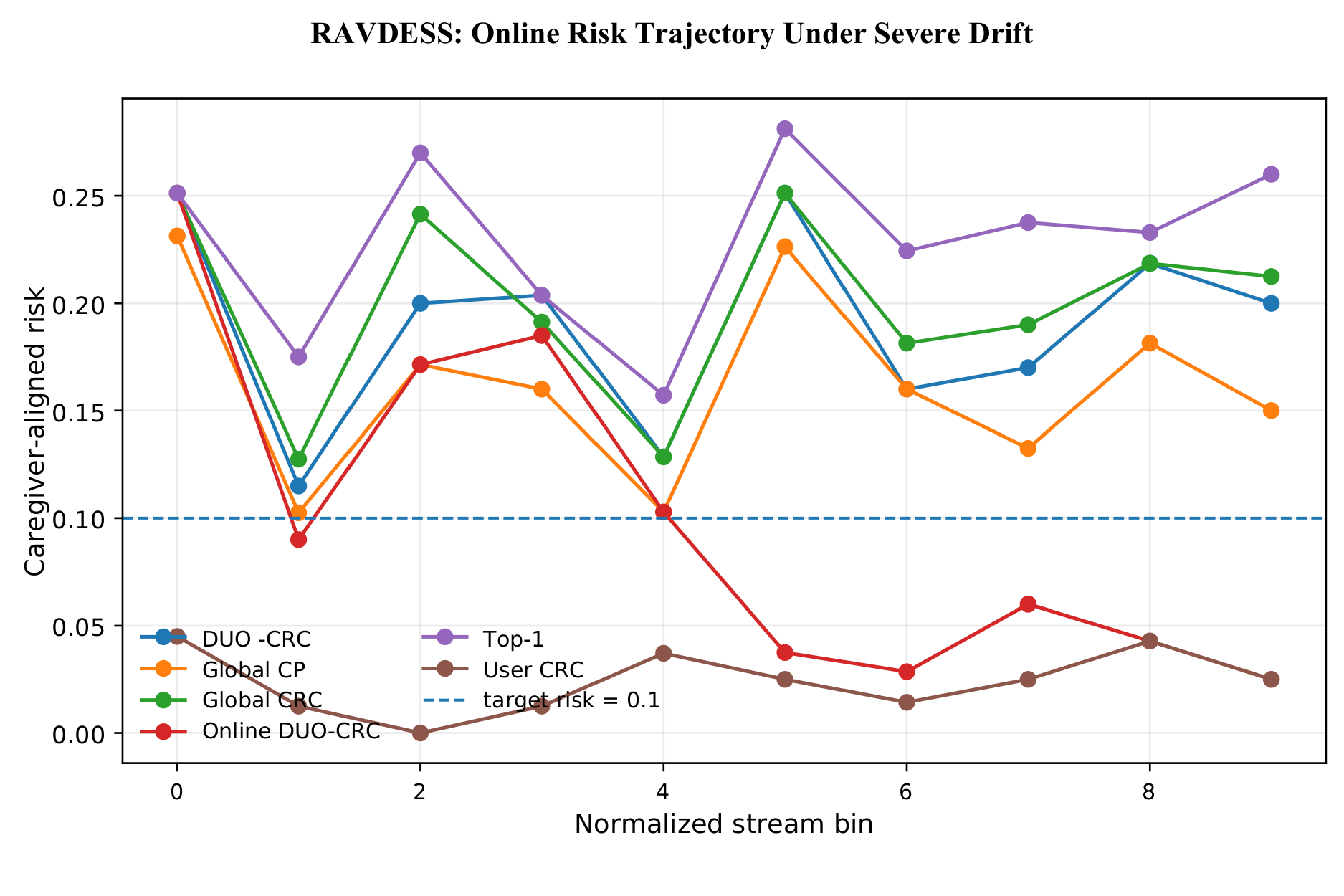}
\end{minipage}
\caption{Severe-drift online risk trajectories. Online DUO-CRC uses recent labeled user evidence, while static methods retain fixed post-onboarding thresholds.}
\label{fig:trajectory}
\end{figure}

Fig.~\ref{fig:trajectory} shows stream-level behavior during severe synthetic drift. Static methods retain fixed post-onboarding thresholds, whereas Online DUO-CRC recomputes its threshold using recent labeled user evidence. The trajectories therefore illustrate label-dependent online adaptation under the evaluated stream protocol rather than label-free deployment adaptation.

The combined results show that set-valued prediction can trade output specificity for lower asymmetric risk. Online DUO-CRC adapts this trade-off during the evaluated stream, rather than forcing a fixed singleton or a uniformly broad prediction set.

\subsection{Interpretation, Limitations, and Implications}
\label{subsec:discussion}

Online DUO-CRC reduces observed mean and worst-user risk under the evaluated synthetic drift while producing intermediate prediction-set sizes; it is therefore interpreted as an empirical risk--set-size method rather than a universally lowest-risk or clinically validated approach. More conservative baselines can achieve lower risk by returning broader sets, and the present experiments do not establish what set size is optimal for real coaching use.

Several limitations bound these findings. Actor identity is a user proxy rather than evidence from autistic users; drift is label-dependent and probability-level, and online adaptation requires post-prediction labels. The asymmetric cost matrix is author-specified rather than stakeholder-elicited. RAVDESS contains 2,112 paired rows from 1,056 underlying performances, and results use one actor split and seed 42. Runtime, sensitivity, statistical significance, and adaptive-online-baseline comparisons were not evaluated. These limitations motivate future validation rather than altering the empirical comparisons reported here.

\FloatBarrier

\section{Conclusion}

This paper presented Online DUO-CRC, a drift-aware user-conditional method built on conformal risk-control calibration for autism-oriented multimodal emotion coaching. Combining global calibration, onboarding-based shrinkage, and label-dependent online recalibration reduces observed mean and worst-user asymmetric risk relative to deterministic and static baselines under the evaluated synthetic drift. The results establish an empirical risk--set-size trade-off under actor-disjoint evaluation, not clinical autism validity or a distribution-free guarantee for the shrinkage and online adaptations. Future work should validate the framework with realistic sensor drift, stakeholder-informed costs, and target-user data.

\FloatBarrier
\appendix
\section{Modality Comparison}
\label{app:modality}

Table~\ref{tab:modality_comparison} compares the already-evaluated audio-only, video-only, and fused models on held-out test users.

\begin{table}[H]
\centering
\caption{Held-out test-user performance by input modality.}
\label{tab:modality_comparison}
\small
\begin{tabular}{llccccc}
\toprule
Dataset & Modality & Acc. & Macro-F1 & NLL & Brier & ECE \\
\midrule
CREMA-D & Audio & 0.357 & 0.352 & 1.650 & 0.773 & 0.110 \\
        & Video & 0.584 & 0.570 & 1.447 & 0.628 & 0.240 \\
        & Fused & \textbf{0.663} & \textbf{0.656} & \textbf{1.268} & \textbf{0.535} & 0.197 \\
\midrule
RAVDESS & Audio & 0.455 & 0.428 & 2.516 & 0.906 & 0.410 \\
        & Video & 0.502 & 0.481 & 2.763 & 0.866 & 0.400 \\
        & Fused & \textbf{0.650} & \textbf{0.630} & \textbf{2.029} & \textbf{0.604} & \textbf{0.257} \\
\bottomrule
\end{tabular}
\end{table}

Fusion provides the strongest overall predictive performance on both datasets, supporting its use in the subsequent calibration experiments.

\section{Complete Risk-Control Results}
The full clean, mild-drift, and severe-drift results are reported in Table~\ref{tab:fullresults}. This appendix supports the main severe-drift analysis by showing that the same risk-efficiency pattern is visible across the clean and mild-drift settings.
\scriptsize
\renewcommand{\arraystretch}{0.85}
\setlength{\tabcolsep}{0.5pt}
\setlength{\LTleft}{0pt}
\setlength{\LTright}{0pt}
\begin{longtable}{@{\extracolsep{\fill}} l l p{2.2cm} c c c c c c c c @{}}
\caption{Complete clean, mild-drift, and severe-drift results with all reported metrics.}\label{tab:fullresults}\\
\toprule
\textbf{Dataset} & \textbf{Scenario} & \textbf{Method} & \textbf{$n$} & \textbf{Risk} & \makecell{\textbf{Worst}\\\textbf{risk}} & \makecell{\textbf{CVaR20}\\\textbf{risk}} & \textbf{Miscover.} & \textbf{Coverage} & \makecell{\textbf{Avg. set}\\\textbf{size}} & \makecell{\textbf{Singleton}\\\textbf{rate}} \\
\midrule
\endfirsthead
\caption[]{Complete clean, mild-drift, and severe-drift results with all reported metrics (continued).}\\
\toprule
\textbf{Dataset} & \textbf{Scenario} & \textbf{Method} & \textbf{$n$} & \textbf{Risk} & \makecell{\textbf{Worst-user}\\\textbf{risk}} & \makecell{\textbf{CVaR20-user}\\\textbf{risk}} & \textbf{Miscoverage} & \textbf{Coverage} & \makecell{\textbf{Avg. set}\\\textbf{size}} & \makecell{\textbf{Singleton}\\\textbf{rate}} \\
\midrule
\endhead
\bottomrule
\endlastfoot
\multirow{18}{*}[-0.3em]{CREMA-D}
& \multirow{6}{*}[-0.2em]{Clean}
& Top-1          & \multirow{6}{*}[-0.2em]{1254} & 0.194 & 0.344 & 0.301 & 0.340 & 0.660 & 1.000 & 1.000 \\
& & Global CP     &       & 0.046 & 0.157 & 0.121 & 0.089 & 0.911 & 2.355 & 0.304 \\
& & Global CRC    &       & 0.092 & 0.206 & 0.178 & 0.171 & 0.829 & 1.730 & 0.496 \\
& & User CRC      &       & 0.094 & 0.170 & 0.158 & 0.167 & 0.833 & 2.061 & 0.565 \\
& & DUO-CRC       &       & 0.105 & 0.191 & 0.173 & 0.192 & 0.808 & 1.603 & 0.570 \\
& & Online DUO-CRC&       & 0.103 & 0.164 & 0.145 & 0.190 & 0.810 & 1.726 & 0.585 \\
\addlinespace[2pt]
& \multirow{6}{*}[-0.2em]{Mild drift}
& Top-1          & \multirow{6}{*}[-0.2em]{1254} & 0.199 & 0.344 & 0.303 & 0.348 & 0.652 & 1.000 & 1.000 \\
& & Global CP     &       & 0.023 & 0.071 & 0.060 & 0.044 & 0.956 & 4.168 & 0.160 \\
& & Global CRC    &       & 0.090 & 0.199 & 0.174 & 0.167 & 0.833 & 2.118 & 0.297 \\
& & User CRC      &       & 0.089 & 0.170 & 0.153 & 0.156 & 0.844 & 2.481 & 0.480 \\
& & DUO-CRC       &       & 0.105 & 0.191 & 0.172 & 0.191 & 0.809 & 1.911 & 0.404 \\
& & Online DUO-CRC&       & 0.096 & 0.136 & 0.127 & 0.175 & 0.825 & 2.274 & 0.418 \\
\addlinespace[2pt]
& \multirow{6}{*}[-0.2em]{Severe drift}
& Top-1          & \multirow{6}{*}[-0.2em]{1254} & 0.209 & 0.344 & 0.306 & 0.365 & 0.635 & 1.000 & 1.000 \\
& & Global CP     &       & 0.023 & 0.071 & 0.060 & 0.044 & 0.956 & 4.168 & 0.160 \\
& & Global CRC    &       & 0.085 & 0.193 & 0.170 & 0.162 & 0.838 & 2.900 & 0.262 \\
& & User CRC      &       & 0.093 & 0.189 & 0.162 & 0.163 & 0.837 & 2.653 & 0.436 \\
& & DUO-CRC       &       & 0.100 & 0.181 & 0.159 & 0.181 & 0.819 & 2.523 & 0.374 \\
& & Online DUO-CRC&       & 0.080 & 0.123 & 0.107 & 0.146 & 0.854 & 3.215 & 0.346 \\
\midrule
\multirow{18}{*}[-0.3em]{RAVDESS}
& \multirow{6}{*}[-0.2em]{Clean}
& Top-1          & \multirow{6}{*}[-0.2em]{380} & 0.214 & 0.401 & 0.401 & 0.353 & 0.647 & 1.000 & 1.000 \\
& & Global CP     &       & 0.160 & 0.346 & 0.346 & 0.271 & 0.729 & 1.353 & 0.708 \\
& & Global CRC    &       & 0.193 & 0.376 & 0.376 & 0.318 & 0.682 & 1.150 & 0.853 \\
& & User CRC      &       & 0.023 & 0.087 & 0.087 & 0.042 & 0.958 & 4.079 & 0.332 \\
& & DUO-CRC       &       & 0.183 & 0.364 & 0.364 & 0.305 & 0.695 & 1.216 & 0.803 \\
& & Online DUO-CRC&       & 0.165 & 0.345 & 0.345 & 0.274 & 0.726 & 1.355 & 0.779 \\
\addlinespace[2pt]
& \multirow{6}{*}[-0.2em]{Mild drift}
& Top-1          & \multirow{6}{*}[-0.2em]{380} & 0.220 & 0.414 & 0.414 & 0.363 & 0.637 & 1.000 & 1.000 \\
& & Global CP     &       & 0.160 & 0.346 & 0.346 & 0.271 & 0.729 & 1.666 & 0.445 \\
& & Global CRC    &       & 0.194 & 0.376 & 0.376 & 0.321 & 0.679 & 1.153 & 0.853 \\
& & User CRC      &       & 0.023 & 0.087 & 0.087 & 0.042 & 0.958 & 4.179 & 0.266 \\
& & DUO-CRC       &       & 0.183 & 0.364 & 0.364 & 0.305 & 0.695 & 1.229 & 0.789 \\
& & Online DUO-CRC&       & 0.149 & 0.314 & 0.314 & 0.247 & 0.753 & 2.221 & 0.653 \\
\addlinespace[2pt]
& \multirow{6}{*}[-0.2em]{Severe drift}
& Top-1          & \multirow{6}{*}[-0.2em]{380} & 0.230 & 0.421 & 0.421 & 0.379 & 0.621 & 1.000 & 1.000 \\
& & Global CP     &       & 0.162 & 0.346 & 0.346 & 0.276 & 0.724 & 1.705 & 0.439 \\
& & Global CRC    &       & 0.200 & 0.383 & 0.383 & 0.332 & 0.668 & 1.429 & 0.579 \\
& & User CRC      &       & 0.024 & 0.093 & 0.093 & 0.045 & 0.955 & 4.613 & 0.182 \\
& & DUO-CRC       &       & 0.191 & 0.371 & 0.371 & 0.321 & 0.679 & 1.508 & 0.532 \\
& & Online DUO-CRC&       & 0.100 & 0.170 & 0.170 & 0.168 & 0.832 & 2.766 & 0.479 \\
\end{longtable}
\vspace{0.5em}
\par\footnotesize
\noindent\textit{Note:} $n$ = number of evaluated stream rows; CVaR20-user risk = mean risk over the worst 20\% of held-out users.

\bibliographystyle{unsrt}
\bibliography{references}

\end{document}